\documentclass[letterpaper,twocolumn,10pt]{article}
\usepackage{usenix2019_v3}
\usepackage{graphicx}
\usepackage{booktabs}
\usepackage{array}
\usepackage[font=small,skip=4pt]{caption}
\newcolumntype{L}[1]{>{\raggedright\arraybackslash}p{#1}}
\usepackage{amsmath}
\usepackage{listings}
\usepackage{enumitem}
\usepackage[capitalize]{cleveref}
\usepackage{xurl}
\crefname{figure}{Figure}{Figures}\Crefname{figure}{Figure}{Figures}
\setlist{nosep,leftmargin=*}
\newcommand{\sys}{\textsc{CanonKV}}
\newcommand{\x}{$\times$}
\newcommand{\takeaway}[1]{\smallskip\noindent\fbox{\parbox{\dimexpr\columnwidth-2\fboxsep-2\fboxrule}{\small\textbf{Takeaway.} #1}}\smallskip}
\begin{document}
\date{}
\title{\Large\bf Residency Is Not Enough: Where Agent Prompts\\
Lose the Prefix Cache, and What the Serving Layer Can Recover}
\author{Abhishek Malvankar\\IBM Research, Yorktown Heights
\and Paul Castro\\IBM Research, Yorktown Heights}
\maketitle

\begin{abstract}
A serving engine stores a key/value (KV) cache for each prompt. It reuses the
cache of an earlier prompt up to the first token that differs. Agents
lose this reuse in two ways. The agent rewrites text it sent earlier,
or the engine removes old cache entries when memory is full.
We call these losses rewrites and eviction. We measured both losses on the
production Claude Code traces that llm-d replays and on other public
agent traces. We surveyed the default context management
of 19 agent harnesses in source. Production traffic is almost
append-only. Each new prompt is usually the previous prompt plus new
text, and the remaining losses come from specific agent behaviors.
Rewrites and eviction respond differently to cache size. A rewrite
breaks reuse even when the cache is unlimited. When the cache is no
larger than one node's memory, most misses are evictions. The serving
layer can recover a large part of both losses. Our history stabilizer
batches an agent's history rewrites, without changing the agent.
Alone, it cuts prefill, the compute for prompt tokens, per call
by 40\% on 100 live SWE-bench
tasks, with no measurable change in task success. A residency scheduler
keeps an agent's KV cache in memory across tool calls. When both run
together, the stabilizer removes 38\% of the prefill that the
scheduler still leaves, on replays of real agent sessions. We built
the history stabilizer and a rewriter for differently spelled tool
schemas, both as plugins for the llm-d router.
\end{abstract}

\section{Introduction}\label{sec:intro}

LLM agents are now a major source of inference traffic. A chat request
sends only the new text. An agent call resends its full context on
every turn. The context holds the system prompt, the tool definitions,
and the conversation so far, including every tool output. Serving engines
avoid most of this work through prefix caching~\cite{vllm,sglang}. When
a request begins with tokens whose key/value (KV) tensors are already
in GPU memory, the engine skips computing them (\emph{prefill}). It
processes only the new tokens. AgentX~\cite{agentxtraces} contains 393
production Claude Code sessions. llm-d, a Kubernetes-native serving
stack for vLLM, replays them in its agentic
benchmarks~\cite{llmdbench,llmdglm}. In these sessions, main-agent turns
reuse 97.5\% of the previous request as an exact prefix. Sub-agents,
which the main agent starts for subtasks, reuse 88.9\%
(\cref{tab:traces}). On this traffic, llm-d serves 91\% of prefill
tokens from cache. The ceiling is 94\%. It counts the tokens that repeat a prefix
seen in an earlier request~\cite{llmdglm}.

This reuse is fragile because the match is exact. The first token that
differs from a cached prompt ends reuse for the rest of the request.
Agent harnesses run an agent's loop of model and tool calls. They take
explicit steps to keep prompts byte-for-byte stable. Codex CLI sorts
its tools and generates internal ids deterministically, and Goose does
the same, to preserve prompt-cache reuse~\cite{codexcli,goose}. OpenHands shortens its history in large,
infrequent steps, because each shortening invalidates the whole cached
prefix~\cite{openhandscond}. SWE-agent added a \texttt{polling} option
for the same reason~\cite{sweagentpolling}. Vendor guides prescribe the
same rules~\cite{openaicache,anthropiccache,manus}. The layers between
the harness and the engine can undo these measures. A stage that
decodes and re-encodes the request body can reorder the keys of tool
schemas. The chat template passes that key order into the
prompt~\cite{hftojson}. llm-d's routing components did
this~\cite{router2590}.

A second line of work attacks eviction, the other way reuse is lost.
At node scale it is the larger loss. When we replay all 393 AgentX
sessions into one shared cache, a 4M-token capacity drops the hit rate
from 98\% to 59\% (\cref{fig:agentxcache}). Residency schedulers keep an agent's KV cache resident across tool
calls. Examples are ThunderAgent~\cite{thunderagentpaper},
Continuum~\cite{continuum}, KVFlow~\cite{kvflow} and
InferCept~\cite{infercept}. ThunderAgent
reports near-complete hit rates on mini-swe-agent and
OpenHands~\cite{thunderagentpaper}. These systems assume that each
context extends the previous one as a prefix. We ask what happens when
it does not. These rewrite losses arise even with an unbounded cache.
They set a ceiling on what any residency policy can achieve. Running
ThunderAgent on real SWE-agent sessions confirms this. It raises the
hit rate of untrimmed prompts from 34\% to 86\% under memory pressure.
With elision, it reaches only 56\% (\cref{tab:residency}).

In this paper, we ask where agent prompts lose prefix reuse in
practice. We also ask what the serving layer can recover without controlling
the agent. We analyze the two trace sets that llm-d replays, AgentX and
Exgentic~\cite{exgentictraces}. We also analyze public OpenHands and
SWE-agent trajectories, real MCP (Model Context Protocol) tool servers, and real multi-user
code. We replay the public trajectories on H100 GPUs with vLLM and the
llm-d Router, separating two sources of lost reuse.

First, we find that \emph{cross-request re-spelling is rare}. Some
context is equivalent but serialized differently. A
\emph{canonicalizer}, a rewriter that maps every equivalent spelling to
one standard form, would make it byte-identical. We built and
validated such a canonicalizer for tool schemas and code
(\cref{sec:canon}). In the traffic we study, however, the agents of each harness
already send byte-identical shared context (99.4\% and 99.8\% cached,
\cref{sec:where}). Framework differences in MCP tool definitions are
semantic, not syntactic. Real users' code recurs mostly verbatim.
Canonicalization would cut its prefill by only 1.03--1.16\x. Where
re-spelled tool schemas do recur, a CPU KV tier (host memory for
evicted blocks) recovers most of what canonicalization would save
(\cref{sec:canon}).

Second, we find that \emph{in-session loss is concentrated in specific
agent behaviors}. Production Claude Code sessions keep their prompts
almost append-only. An exact prefix cache misses 1.2\% of main-agent
and 3.9\% of sub-agent prompt tokens. The few rewrites they do make
replace the whole context, not old tool output. A tool-calling harness
that re-selects its tools before every call recomputes 27.4\% of its
prefill. Some agents save context by replacing old tool output with a
short placeholder. We call this \emph{elision}. Elision changes an
early part of the prompt every turn. On 5,997 real SWE-agent sessions,
sliding elision lowers the hit rate from 95\% to 70\%. A survey of 19
agent harnesses (\cref{tab:survey}) shows that none rewrites old tool
output on every turn by default. Five rewrite it by default, in
batches, when a threshold is crossed (Gemini CLI, Qwen Code,
deepagents, Kilo Code, Claude Code). All five also compact the whole
history at a threshold, as 16 of the 19 harnesses do. Batched rewriting
is now the norm, and each batch still invalidates the prefix. Applying
replacements in batches is a known remedy inside the
agent~\cite{sweagentpolling,openhandscond}. Only one surveyed harness
exposes it, as an opt-in option.

We move this remedy into the serving path. Our \emph{history
stabilizer} defers an agent's elisions and applies them in batches. It
does not modify the agent. It runs as a plugin inside the llm-d router
(\cref{sec:llmd}). At equal prompt growth, the stabilizer comes within
2--4 points of agent-side batching (\cref{tab:frontier}). It gives
agents without that option nearly the same reuse. On live SWE-bench
tasks, it reduces prefill per call by 40\%, with task success
equivalent to the baseline within $\pm$4.6 points (\cref{sec:success}).

Our contributions are as follows:
\begin{itemize}
\item A measurement study of where agent prompts lose prefix reuse,
over the two agentic trace sets llm-d replays, public trajectories, MCP
servers, real multi-user code, and the default context management of 19
agent harnesses (\cref{sec:where}).
\item Evidence that residency and byte stability are complementary. The
rewrite losses we measure survive an unbounded cache, and a bounded-cache
simulation shows eviction dominating at node scale (\cref{sec:where}).
With ThunderAgent, the stabilizer removes 38\% of the prefill the
scheduler leaves. Alone, it removes 7\%; once the pool saturates, its
gain nearly disappears (\cref{sec:session}).
\item A history stabilizer that batches an agent's elisions in the
serving path, with safety bounds, shared state for replicas, live
SWE-bench results and its reuse-versus-growth frontier
(\cref{sec:session}).
\item Two plugins for llm-d's Inference Payload Processor, patches for
prefix-breaking paths in vLLM Agentic API (the Responses-API
server~\cite{responsesapi} that llm-d's agentic guide
deploys~\cite{agenticapi}), and the accuracy cost of
canonicalization (\cref{sec:llmd,sec:canon}).
\end{itemize}

\section{Background}\label{sec:bg}

\paragraph{Exact prefix caching.} vLLM splits a prompt into 16-token
blocks and hashes each block together with everything before it. A block
is reused only if the same hash was seen, so reuse requires identical
tokens from the start of the prompt~\cite{vllmapc}. We report the
\emph{hit rate} as the share of prompt tokens served from cache. The
llm-d Router pairs an Envoy proxy with an Endpoint Picker (EPP). The
EPP routes by prefix cache. It sends each request to the model-server
pod most likely to hold its prefix~\cite{llmdkv}. Engines can also
keep evicted blocks in host memory and reload them; we call this a
\emph{CPU KV tier}.

\paragraph{What an agent sends.} An agent request contains a system
prompt, a list of \emph{tool schemas}, and the conversation history.
The history has user turns, model turns with tool calls, and tool
outputs. We call a tool output an \emph{observation}. Each turn appends
to the history. If nothing earlier
changes, the whole previous prompt is a cached prefix and only the new
turn is computed.

\paragraph{How agents change the prefix.} Because histories grow quickly, agents trim them in one of three common styles:
\begin{itemize}
\item \emph{Sliding elision} replaces every observation older than
the last $N$ with a short placeholder (a \emph{marker}). SWE-agent's
\texttt{LastNObservations}~\cite{sweagent} and OpenHands' masking
condenser~\cite{openhands,openhandscond} work this way. Each turn, one
more observation leaves the window. The prompt then changes near its
start.
\item \emph{Threshold compaction} replaces the history with a
model-written summary when the context is too long (OpenHands'
summarizing condenser, Codex, vLLM Agentic API). This invalidates the
cached prefix once per compaction.
\item \emph{Truncation} drops the oldest turns on a context error
(OpenHands' default \texttt{ConversationWindowCondenser}).
\end{itemize}
SWE-agent's \texttt{polling} option elides in blocks. It moves the
cut-off only every $k$ turns. Between moves, the prompt is
\emph{append-only}: it grows only at its end, and stays fully
cached~\cite{sweagentpolling}.

\paragraph{Equivalent context across requests.} Two requests can also
carry the same content spelled differently, such as tool schemas
serialized by different SDKs, or the same function under different
variable names. A
rewrite can map both to one \emph{canonical} spelling. We define
levels J1--J3 for schemas and L1--L3 for code (\cref{sec:canon},
\cref{tab:terms}).

\begin{table}[t]
\centering\footnotesize
\caption{Terms used in this paper.}\label{tab:terms}
\setlength{\tabcolsep}{3pt}
\begin{tabular}{L{1.85cm}L{5.95cm}}
\toprule
Term & Meaning \\
\midrule
Prefill & Computing the KV cache for prompt tokens; cached tokens skip it. \\
TTFT & Time to first token, the latency until output starts. \\
CPU KV tier & Host memory that holds evicted cache blocks for reuse (vLLM's KV offload~\cite{vllmoffload}). \\
Harness & Program that runs an agent's loop of model and tool calls. \\
Observation & Output of a tool call, sent back to the model. \\
Elision, marker & Replacing an old observation with a short placeholder (the marker). \\
Append-only & A prompt that only grows at its end, so it stays cached. \\
\texttt{polling} & SWE-agent option that elides in blocks of $k$ turns. \\
Stabilizer & Our gateway stage that defers elisions and applies them in blocks. \\
Canonical form & One standard spelling for equivalent content. \\
J1--J3 & Tool-schema rewrites (sort keys, sort tools, normalized
schemas). \\
L1--L3 & Code rewrites (layout, renamed locals, language-neutral
form). \\
EPP & Endpoint Picker, the llm-d Router component that picks a pod. \\
IPP & llm-d Inference Payload Processor, an Envoy external-processing (ext-proc) service that may rewrite request bodies. \\
Agentic API & vLLM Agentic API, a stateful Responses-API server. \\
\bottomrule
\end{tabular}
\end{table}

\subsection{Methodology}\label{sec:method}
\paragraph{Hardware and software.} All GPU experiments run on H100-80GB
GPUs in an OpenShift cluster, one GPU per engine unless stated. Engines
are unmodified \texttt{vllm/vllm-openai:v0.23.0}~\cite{vllm} with automatic prefix
caching and per-request cached-token reporting
(\texttt{-{}-enable-prompt-tokens-details}). Tool-calling engines use each
model's own vLLM tool parser. Multi-replica runs use the llm-d Router
with three EPP plugins, \texttt{approx-prefix-cache-producer},
\texttt{prefix-cache-affinity-filter} and \texttt{token-load-scorer}.
Together they prefer a pod that already caches the request's prefix,
balanced against load. We evaluate Qwen3-30B-A3B~\cite{qwen3}, a
mixture-of-experts model, plus Mistral-Small-24B,
Granite-3.3-8B, Granite-8B-Code~\cite{granitecode}, Qwen2.5-Coder-7B and 32B~\cite{qwen25coder}, Qwen2.5-72B and gpt-oss-120b~\cite{gptoss}.

\paragraph{Data.} We use recorded traffic wherever possible. Agent
traces come from the two trace sets that llm-d's benchmarks replay.
AgentX records 393 Claude Code sessions, with prompt block hashes
only~\cite{agentxtraces}. Exgentic records 10,056 sessions of five
harnesses on six benchmarks, with full messages~\cite{exgentictraces}.
We also use public trajectories of OpenHands (SWE-Gym~\cite{swegym})
and SWE-agent (Nebius~\cite{nebiustraj}), the WildChat
logs of real ChatGPT conversations~\cite{wildchat}, and human solutions to
programming-contest problems (APPS~\cite{apps}). We further use
CodeSearchNet repositories~\cite{codesearchnet}, HumanEval-X~\cite{humanevalx}, live MCP~\cite{mcp}
servers, SWE-bench~\cite{swebench} issues, and Microsoft's public Azure inference trace
for request sizes and timing~\cite{splitwise}. Synthetic workloads (renamed code, multi-SDK tool serializations) are labeled as such.
These datasets are recordings. They give realistic sizes, timing and
prefix shape, but not live traffic (\cref{sec:ops}).

\paragraph{Measurement rules.} Every comparison sends the same requests to each \emph{arm}, or configuration under test. Session replays, live-agent runs and Agentic API runs use a
fresh engine (empty cache) per run, in random arm order. Tool-call accuracy runs use a fixed order on one engine, with a repeated
baseline run bounding any order effect. We compute prefill as prompt tokens minus the engine-reported cached tokens and report latency as TTFT. All intervals are 95\% confidence intervals (CIs). For accuracy, we resample whole toolboxes or tasks, so correlated requests are not counted as independent.
Text-only numbers are tabulated with their sources in the artifact's
supplementary results (S1--S10), recomputed from the recorded data.

\section{System}\label{sec:system}

\begin{figure}[t]
\centering
\includegraphics[width=\columnwidth]{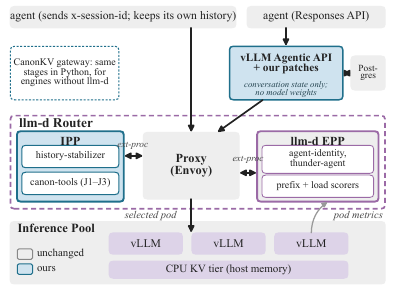}
\caption{Our components (blue) in the llm-d stack, based on llm-d's
own architecture diagram. The router's proxy calls the IPP, which runs
our two plugins. It then calls the EPP over ext-proc. The EPP admits
the session (\texttt{thunder-agent}) and picks a vLLM pod. vLLM Agentic
API runs no
model. It stores conversations and sends stateless requests to the router,
as in llm-d's agentic guide.}\label{fig:arch}
\end{figure}

\Cref{fig:arch} shows the deployment. \sys{} is a set of stages in the
request path. Each stage is optional and fails open. On any error, it
forwards the request unchanged. In llm-d, the stages run inside the
router as Inference Payload Processor (IPP) plugins, with no extra
hop. For other engines, the same stages run in a standalone
OpenAI-compatible gateway:
\begin{enumerate}
\item \textbf{History stabilizer} (\cref{sec:session}) batches an
agent's placeholder replacements within a named session.
\item \textbf{Tool-schema canonicalizer} (J1--J3, \cref{sec:canon})
rewrites the \texttt{tools} field into one spelling (sorted keys,
normalized schema forms).
\item \textbf{Code canonicalizer} (L1--L3, \cref{sec:canon}) rewrites
reference code in the prompt into one form (normalized layout, renamed
locals, or a language-neutral form).
\end{enumerate}
The gateway also tags each request with a per-tenant
\texttt{cache\_salt}, a secret-keyed hash of the tenant id. vLLM mixes
the salt into its block hashes, so cache entries are shared only
within a tenant. Without the salt, prompt caches leak across tenants
through timing~\cite{ndss25leak,auditcache,earlybird,cachemecatchyou}.
For llm-d, the stabilizer and schema stages are Go plugins for the IPP, and we patched vLLM Agentic API (\cref{sec:llmd}).

\paragraph{Implementation.} The gateway is about 4k lines of Python (a
Kubernetes Deployment, two replicas). The IPP plugins are about 3.7k
lines of Go. The Agentic API patches are in Rust. The canonicalizers
use tree-sitter~\cite{treesitter} (code), \texttt{sqlglot} (SQL), and
a JSON-Schema allowlist (tools). Stabilizer state lives in process or
in Redis. A per-request
header turns any stage off, for \emph{shadow A/B tests}. We developed
these components with the help of AI coding agents; the authors
reviewed and tested all code and take responsibility for it.

\paragraph{Tenant isolation costs reuse (S2).} A second tenant reuses
none of an identical prompt. On renamed JavaScript (\cref{sec:canon}),
canonicalization's saving falls from 4.1\x{} with one tenant to
2.3\x{} with 16.

\paragraph{Gateway overhead (S1).} With 4 workers, the gateway adds
1.2--1.9\,ms median latency per request. It sustains 828\,req/s
against a GPU-free simulator.
Rewriting a function costs 3.0\,ms (0.37\,ms cached). The Go plugins
add 0.09--0.16\,ms (schemas) and 0.16\,ms
(stabilizer).

\section{Where Agent Prompts Lose Reuse}\label{sec:where}

We find that, in the traffic we study, little reuse is lost across
requests. Within sessions the loss depends on the agent. Production
Claude Code main agents lose little, but sub-agents, one tool-calling
harness, and agents that elide old tool output lose a large share.
\cref{sec:session,sec:canon} evaluate remedies.

\paragraph{Production and benchmark agent traces.} We first measure the
two agentic trace sets that llm-d's benchmarks replay (\cref{tab:traces}).
AgentX records the hashes of each prompt's 64-token KV blocks; Exgentic
records full messages, which we render into 64-character blocks. For
each request, we compare the prompt with the previous request of the
same stream (the same agent, sub-agent, or LLM role). We count a
\emph{rewrite} when the previous prompt is not a prefix of the new one.

\begin{table}[t]
\centering\small
\caption{Exact prefix reuse against the previous request of the same
stream, in the agentic traces llm-d replays. A stream is one agent or
sub-agent (AgentX) or one LLM role within a session (Exgentic). Rewrite is
the share of requests whose previous prompt is not a prefix. Recompute
is the share of follow-up prompt tokens after the first changed block
of a rewrite.
Blocks: 64 tokens (AgentX), 64 rendered characters (Exgentic).}\label{tab:traces}
\setlength{\tabcolsep}{2.5pt}\footnotesize
\begin{tabular}{lrrrr}
\toprule
Trace / stream & Requests & Reuse & Rewrite & Recompute \\
\midrule
AgentX main agents & 56,798 & 97.5\% & 8.7\% & 1.8\% \\
AgentX sub-agents & 42,029 & 88.9\% & 26.0\% & 9.1\% \\
\midrule
Exgentic, 4 harnesses$^\ast$ & 205,052 & 95.8--97.0\% & $\le$1.0\% & $\le$0.7\% \\
Exgentic, shortlisting & 15,033 & 71.5\% & 32.1\% & 27.4\% \\
\bottomrule
\end{tabular}\\[2pt]
{\footnotesize $^\ast$\texttt{claude\_code}, \texttt{openai\_solo}, \texttt{smolagents\_code}, \texttt{tool\_calling}.}
\end{table}

\begin{figure}[t]
\centering
\includegraphics[width=\columnwidth]{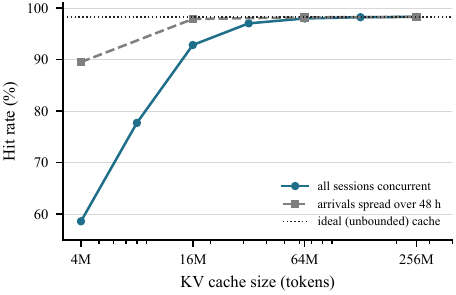}
\caption{All 393 AgentX sessions replayed into one simulated
exact-prefix cache with LRU eviction (64-token trace blocks; a single
shared cache is the best case). The dotted line is the unbounded cache
that produces \cref{tab:traces}. At 4M tokens, 96\% of the concurrent
miss is eviction and 84\% of the spread miss; the divergence share of
the miss rises from 1\% to 19\% as the cache grows.}\label{fig:agentxcache}
\end{figure}

In AgentX, rewrites cost main agents only 1.8\% of prefill. Sub-agent
streams are different. In them, 26\% of requests rewrite earlier
context, costing 9.1\% of their prefill. In Exgentic, four of five harnesses keep their prompts
almost append-only (at most 1\% of calls rewrite). The fifth,
\texttt{tool\_calling\_with\_shortlisting}, selects a new subset of about
30 of the environment's 468 tools before each call. The tool list is
rendered before the conversation, so changing it invalidates everything
after it. As a result, 32.1\% of calls rewrite and 27.4\% of prefill is
recomputed.
The conversation text itself is a prefix of the previous call's in 99\%
of calls. Comparing with only the previous request overstates loss. An
exact prefix cache can reuse any earlier prompt in the session. Under an
unbounded per-session cache, AgentX misses 1.2\% of main-agent and 3.9\%
of sub-agent prompt tokens (0.37B missed tokens in total). Most of the
miss is new or unmatched. 58\% of it is content appended at the end,
and 23\%
comes from requests that share no block with any earlier prompt. The
remaining 19\% diverges after a shared prefix, and most of these
divergences rewrite the system context or the whole history, not old
tool output. The divergence falls at the first block for 80--86\% of
recomputed tokens, and compaction causes another 14--15\%. A history
stabilizer could therefore defer at most 17--19\% of the divergence
recompute, which is 0.3\% of main-agent and 1.6\% of sub-agent prompt
tokens.

Claude Code traffic is close to append-only, so
a stabilizer replay of AgentX would report roughly zero gain. Such a
replay could not run anyway. It must synthesize token text from the
block hashes~\cite{llmdbench}, leaving no placeholders to recognize.
The hashes do suffice to simulate eviction. We evaluate the stabilizer
on agents that do elide (\cref{sec:session}). \Cref{fig:agentxcache} replays all 393 sessions concurrently
into one shared exact-prefix cache with LRU eviction. Its smallest
capacity, 4M tokens, drops the hit rate from 98\% to 59\%. For the 30B
model in our experiments, this is 366\,GiB of KV; one median request
alone needs 13\,GiB. 96\% of that miss is eviction. Eviction fades only
near 256M
tokens (23\,TiB of KV; 1,800 median requests). Spreading arrivals over
48 hours ($\approx$23 sessions concurrent) raises the 4M-token hit rate
to 90\%. 84\% of the miss is still eviction. Arrivals move the knee,
not the conclusion.

On production-shaped traffic,
node-scale caches lose reuse to eviction; residency scheduling
addresses this (\cref{tab:residency,tab:capacity}). No capacity
recovers the rewrite loss.

\paragraph{Shared context is identical across requests.}
In public datasets, the agents of each harness send \emph{one} byte-identical shared
context, the system prompt plus tools. We measured 6,055 OpenHands
trajectories (SWE-Gym, 9 configurations) and 26,679 SWE-agent
trajectories (3 models). An exact prefix cache already serves 99.4\%
and 99.8\% of it, respectively. Across the five Exgentic harnesses on
one benchmark, our schema canonicalizer (J1+J3, \cref{sec:canon})
merges only 3--8 distinct tool texts (39 to 31 on
SWE-bench). They differ in which tools they offer, not in spelling.

\paragraph{Framework differences are mostly semantic (S4).} Three frameworks (LangChain MCP adapters, OpenAI Agents SDK, LlamaIndex) connected to four live MCP servers (124 tools). The same tool reaches the model in three different forms, one per
framework. Only an added empty \texttt{properties:\{\}} is pure
spelling; the other differences (strict mode marking all fields
required, and LlamaIndex omitting \texttt{additionalProperties}) change
meaning.

\paragraph{Code recurs verbatim across users (S4).} We simulate an
exact prefix cache of unlimited size over two real
collections of code. We count only reuse across
different users. The collections are 28,804 human contest solutions
(APPS) and 18,126
functions pasted into ChatGPT by 1,160 users (WildChat~\cite{wildchat}).
Although 25--32\% of functions have an equivalent twin elsewhere, most twins are already byte-identical. Canonicalizing code therefore reduces context prefill by only 1.03\x{} on APPS and 1.16\x{} on WildChat, where most of the gain comes from removing comments. When SWE-bench issues are replayed with the sizes and arrivals of Microsoft's Azure trace~\cite{splitwise}, only about 1\% of context tokens are reusable as a prefix. This holds with or without rewriting.

\paragraph{Elision rewrites history within a session.} Public
trajectories do not record the history policy as sent. We therefore
replay every session with at least 8 tool outputs, turn by turn,
through an unbounded per-session prefix cache. This covers 5,997
SWE-agent sessions from one dataset shard (171k turns) and 3,877
OpenHands sessions (\cref{tab:where}). Without trimming, both agents
reach a hit rate of about 95\%. With sliding elision, the hit rate
falls to 70\% for SWE-agent's default and to 40\% for OpenHands'
masking at a 5-event window. Each turn one more old observation becomes
a marker, changing the prompt near its start. Because the replay cache
never evicts, these hit rates are the best any
residency scheduler could reach for these prompts. Even so, sliding
elision leaves 30.0\% of SWE-agent prompt tokens
to compute, against 4.8\% without trimming (6.3\x{} more prefill).
OpenHands masking leaves 59.7\% against 5.3\% (11\x). The stabilizer
brings SWE-agent to 18.5\%, agent-side batching to 12.1\%. Elision is
opt-in in current releases. SWE-agent 1.x's default configuration uses
no sliding elision. OpenHands' configured masking window of 100 events
never triggers on these sessions. These rows measure the cost where
elision is enabled. Threshold summarization and truncation invalidate
the prefix only rarely, keeping hit rates of 93--95\% and 85--94\%,
respectively.

\begin{table}[t]
\centering\small
\caption{Prefix hit rate when replaying real sessions turn by turn
(unbounded per-session cache). Batched policies elide in blocks of $k$.}\label{tab:where}
\setlength{\tabcolsep}{3pt}
\begin{tabular}{lrr}
\toprule
History policy & SWE-agent & OpenHands \\
 & (5,997) & (3,877) \\
\midrule
No trimming & 95.2 & 94.7 \\
Sliding elision (default / window 5) & 70.0 & 40.3 \\
\quad + gateway stabilizer, $k{=}5$ & 81.5 & 61.4 \\
Batched in the agent, $k{=}5$ / $10$ & 87.9 / 90.7 & 65.7 / 77.0 \\
Summarize at threshold & -- & 93.3--94.7 \\
Truncate on context error$^\ddagger$ & -- & 85.3--94.2 \\
\bottomrule
\end{tabular}\\[2pt]
{\footnotesize $^\ddagger$Context limit 50k--200k characters.}
\end{table}

\paragraph{What deployed harnesses do (S9).} The replays above use
policies that current releases make opt-in. We therefore read the
context
management of 19 widely used harnesses in source at their latest
release. 17 are open-source; Claude Code, Amp and Cursor come from
documentation (\cref{tab:survey}). No harness elides old tool output on every turn by
default. Five rewrite old tool output by default when a threshold is
crossed, in batches. Gemini CLI masks old outputs once 30k tokens are
prunable~\cite{geminicli}. Qwen Code clears old results after an idle
period or above 500k characters~\cite{qwencode}. deepagents truncates old
tool arguments at 85\% of the window~\cite{deepagents}. Kilo Code and
Claude Code clear old results~\cite{claudecodecache}. Qwen Code's source
explains the batching. Clearing only to the threshold would rewrite one
more old result on every request. This would break the prompt-cache
prefix each time. Batching makes such rewrites rare, but each
batch still invalidates the cached prefix after the rewrite point. In
total, 16
of 19 harnesses compact their whole history at a threshold. Six change
their tool list within a session through tool search or deferred MCP
loading, none on every call. Only SWE-agent exposes agent-side batching
of a sliding policy, as an opt-in option.

\begin{table}[t]
\centering\footnotesize
\caption{Default context management of 19 agent harnesses, read in
the source code of their latest release (S9 lists files and lines). Elide means rewriting old
tool output in place.}\label{tab:survey}
\setlength{\tabcolsep}{2.5pt}
\begin{tabular}{L{3.1cm}rL{3.9cm}}
\toprule
Default behavior & \# & Examples \\
\midrule
Elide every turn (sliding) & 0 & SWE-agent, OpenCode~\cite{opencode}, Goose (opt-in) \\
Elide at a threshold, in batches & 5 & Gemini CLI, Qwen Code, deepagents \\
Compact history at a threshold & 16 & Codex, OpenHands, Cline, Roo \\
Tool list changes in session & 6 & Codex, Claude Code, Amp, Cursor \\
Batch or preserve cache & 9 & Gemini CLI, Qwen Code, Goose \\
\bottomrule
\end{tabular}
\end{table}

\takeaway{Across requests, the agent traffic we study is already
byte-consistent (99.4--99.8\% of shared context cached). Within
sessions, loss concentrates in per-call tool shortlisting (27.4\% of
prefill recomputed) and sliding elision (70\% vs.\ 95\% hit rate,
\cref{tab:where}). At node-scale KV capacities, eviction dominates even
production-shaped traffic (\cref{fig:agentxcache}).}

\section{History Stabilization}\label{sec:session}

Batching an agent's placeholder replacements inside the agent itself
recovers 71--82\% of the reuse that sliding elision loses
(\cref{tab:where}). Our
stabilizer recovers 46\% of it for agents that lack this option, with no
measurable change in task success (\cref{sec:success}).

\paragraph{Batching in the agent.} With SWE-agent's
\texttt{polling}, the cut-off for placeholders moves every $k$ turns, so
the prompt is append-only in between. The cost is prompts 7--14\%
longer in the replays below. Each policy received the same 844 turns of
48 sessions on an H100 with Qwen3-30B-A3B (8 at a time, 64 tokens per
turn, 3 runs). Compared to
sliding elision, batching reduces prefill per turn by 2.3--3.0\x{} and
raises throughput by 1.15--1.26\x{}. p99 TTFT, the time to the first
output token, does not change significantly (\cref{tab:session}).

\paragraph{The same fix in the serving path.} The \emph{history stabilizer} brings batching to agents that lack it. For each session that the client names with an \texttt{x-canon-session} header and a tenant id, the stabilizer records what it forwarded in the previous turn. When the agent replaces an older observation with a known placeholder
and nothing else changes, the stabilizer keeps forwarding the full text
it sent before. We call this \emph{deferring} the replacement. It applies the deferred replacements together once $k$
are pending or the oldest has waited more than $k$ turns.

\begin{table}[t]
\centering\small
\caption{Real SWE-agent sessions replayed on Qwen3-30B-A3B (one H100),
each policy receiving the same turns, fresh engine per run, 3 runs; sets A and B are
the same sessions in separate 3-run batches. Prefill in tokens per turn; TTFT in ms, mean $\pm$
95\% CI.}\label{tab:session}
\setlength{\tabcolsep}{1.6pt}\scriptsize
\begin{tabular}{llrrrrr}
\toprule
Setup & Policy & Hit & Prefill & p50 & p99 & Turns/s \\
\midrule
8 sessions & no elision & 92\% & 563 & 104$\pm$13 & 549$\pm$278 & 7.82 \\
(set A) & sliding (default) & 62\% & 2,028 & 235$\pm$35 & 684$\pm$271 & 6.69 \\
 & batched, $k{=}5$ & 85\% & 865 & 112$\pm$44 & 607$\pm$244 & 7.81 \\
 & batched, $k{=}10$ & 89\% & 669 & 94$\pm$11 & 598$\pm$123 & 7.75 \\
\midrule
8 sessions & sliding (default) & 62\% & 2,028 & 181$\pm$137 & 697$\pm$360 & 6.69 \\
(set B) & + gateway stabilizer$^\S$ & 81\% & 1,029 & 106$\pm$7 & 515$\pm$209 & 7.61 \\
 & batched, $k{=}5$ & 85\% & 865 & 111$\pm$27 & 578$\pm$185 & 7.71 \\
\midrule
24 sessions & sliding (default) & 61\% & 2,010 & 286$\pm$25 & 1332$\pm$84 & 10.33 \\
+ CPU tier & batched, $k{=}5$ & 85\% & 851 & 144$\pm$15 & 1316$\pm$186 & 12.96 \\
\bottomrule
\end{tabular}\\[2pt]
{\footnotesize $^\S$Earlier stabilizer version; offline, it reached
84.8\% and the final one 81.5\% (\cref{tab:where}).}
\end{table}

\begin{figure}[t]
\begin{lstlisting}
on request(session s, messages m):
  if s unknown:            remember(m); forward m
  p = s.agent_prev;  out = []
  if len(m) < len(p) or roles/tool calls changed:
      reset(s, m); forward m              # truncation, rollback
  for i, msg in m:
    if i >= len(p) or msg == p[i]:
      out += s.sent[i] if i < len(p) else msg
    elif is_elision(msg, s.sent[i]) and i < len(m)-2:
      out += s.sent[i]; s.pending += 1    # keep old full text
    else: reset(s, m); forward m          # any other edit
  if s.pending >= k or s.turns_deferred > k or
     size(out) > 1.15 * size(m):
      reset(s, m); forward m              # apply the batch
  s.agent_prev = m; s.sent = out; forward out
\end{lstlisting}
\caption{History stabilizer (simplified). It defers only the agent's own
elisions of older observations and applies them in batches; any other
change is forwarded exactly.}\label{fig:stab}
\end{figure}

\Cref{fig:stab} sketches the algorithm. The stabilizer defers only this
one kind of change. It is conservative in four ways:
\begin{itemize}
\item It recognizes only known placeholder formats (SWE-agent 0.7 and 1.x,
OpenHands' \texttt{<MASKED>}, bracketed placeholders), and only in user
or tool messages other than the last two.
\item Any other difference (an edit, a retry or rollback, a changed tool
call or result, an image, truncation) is forwarded exactly and resets
the session.
\item The forwarded prompt never exceeds 1.15\x{} the agent's own prompt,
since the agent may have elided to fit its context window. A
context-length error from the engine drops the session's state.
\item Sessions need an explicit header and a tenant.
\end{itemize}
121 tests from adversarial cases and randomized edit sequences check these properties; the Go port is checked against them turn by turn (\cref{sec:llmd}).

\paragraph{Results (S3).} Offline, the stabilizer raises SWE-agent's hit
rate from 70\% to 81.5\% (\cref{tab:where}). It stays below agent-side
batching (88\%), because its default growth bound of 1.15\x{} forces it
to apply elisions sooner.
\Cref{tab:frontier} separates the mechanism from that bound. At equal
prompt growth, the stabilizer reaches 85.4\% against 87.9\% for
\texttt{polling}. With $k{=}20$ it reaches 87.1\% at 1.13\x{} prompts,
against 90.7\% at 1.14\x. The remaining gap is batches applied early at
the agent's context limit.

\begin{table}[t]
\centering\small
\caption{Reuse versus prompt growth on all 5,997 SWE-agent sessions
(unbounded cache). Prompt and prefill relative to sliding elision.}\label{tab:frontier}
\setlength{\tabcolsep}{3pt}
\begin{tabular}{lrrr}
\toprule
Policy & Hit & Prompt & Prefill \\
\midrule
Sliding elision (agent) & 70.0\% & 1.00\x & 1.00\x \\
\texttt{polling} $k{=}5$ (agent) & 87.9\% & 1.07\x & 0.43\x \\
\texttt{polling} $k{=}10$ (agent) & 90.7\% & 1.14\x & 0.35\x \\
Stabilizer $k{=}5$, growth 1.15 (default) & 81.5\% & 1.02\x & 0.63\x \\
Stabilizer $k{=}10$, growth 1.5 & 85.4\% & 1.07\x & 0.52\x \\
Stabilizer $k{=}20$, unbounded & 87.1\% & 1.13\x & 0.49\x \\
No trimming & 95.2\% & 1.64\x & 0.26\x \\
\bottomrule
\end{tabular}
\end{table} On the GPU, an earlier version (84.8\% offline) halves
prefill per turn relative to sliding elision and raises throughput
1.14\x{} (\cref{tab:session}). The released version's gain is likely
somewhat smaller. For OpenHands' masking, which keeps only the last 5
events, it raises the hit rate from 40\% to 61\%. The hit rate reaches
74\% if the forwarded prompt may grow to 2\x{} the agent's own. On the
GPU, over 393 turns and 3 runs, it reduces prefill per turn by 33\% and
raises throughput by 12\%.

\paragraph{When it does not help.} Batching helps only while histories
stay cached between turns. When concurrent sessions evict each other, batching gains little (\cref{tab:residency}); a 96\,GiB CPU tier (\cref{tab:session}) or a residency scheduler restores the gain. The stabilizer has no effect for agents that summarize or truncate (\cref{tab:where}). It also has no effect at OpenHands' configured masking window of 100 events, which never triggers on these sessions.

\paragraph{Capacity on a pool (S10).} To see whether the prefill saving
becomes capacity, we ran a 4-pod llm-d pool. Each pod has one H100 and
8\,GiB of KV cache, with prefix-cache- and load-aware EPP scoring and
the stabilizer as an IPP plugin. Real SWE-agent sessions with sliding
elision arrive as a Poisson process for 10\,min. Each sends its turns
after a 2\,s mean tool time, with the stabilizer on or off per request
(\cref{tab:capacity}). Below saturation, it cuts prefill per turn by
47\% at 40 sessions per minute and by 33\% at 90. It lowers median TTFT
by 18--24\% up to 100 sessions per minute. Capacity does not rise. From 110 sessions per minute, the
pods evict each other's histories (hit rate toward 33\% in both arms).
p99 TTFT is then no better, because the stabilizer keeps prompts
slightly longer. Under a p99 TTFT target of 1\,s, both arms sustain 100
sessions per minute but not 110. Byte stability saves work only while
histories stay resident, which is why we pair it with residency
scheduling.

\begin{table}[t]
\centering\small
\caption{Open-loop session arrivals on a 4-pod llm-d pool (one run per
point; 3-run replays vary by s.d.\ $\le$4\%, \cref{tab:residency}).
Prefill in tokens per turn; TTFT in ms.}\label{tab:capacity}
\setlength{\tabcolsep}{2.6pt}\scriptsize
\begin{tabular}{rlrrrr}
\toprule
Sessions/min & Stabilizer & Hit & Prefill & p50 & p99 \\
\midrule
40 & off / on & 59\% / 79\% & 2,037 / 1,086 & 73 / 60 & 196 / 175 \\
80 & off / on & 48\% / 70\% & 2,583 / 1,562 & 102 / 78 & 278 / 268 \\
90 & off / on & 44\% / 64\% & 2,789 / 1,853 & 116 / 90 & 334 / 331 \\
100 & off / on & 39\% / 53\% & 3,038 / 2,399 & 141 / 116 & 790 / 814 \\
110 & off / on & 35\% / 42\% & 3,229 / 2,957 & 221 / 214 & 1,857 / 2,420 \\
120 & off / on & 33\% / 37\% & 3,333 / 3,203 & 986 / 1,195 & 3,984 / 5,010 \\
\bottomrule
\end{tabular}
\end{table}

\paragraph{Combined with a residency scheduler.} We ran
ThunderAgent~\cite{thunderagentpaper} (commit \texttt{7ddc861}, capacity
scheduling, 1\,s interval) in front of one H100 whose KV cache we limited
to 8\,GiB. We replayed the same 1,729 turns of 96 SWE-agent sessions, 32
at a time. Tool time was seeded exponential (mean 2\,s), with 3 runs
each and the cache reset before each run (\cref{tab:residency}). With requests sent
directly to the engine, sessions evict each other and the
stabilizer saves only 7\% of prefill under elision. ThunderAgent keeps
untrimmed sessions resident (34\% $\to$ 86\% hit rate), but with elision
reaches only 56\%. Adding the stabilizer then cuts prefill per turn by
38\%, from 2,277 to 1,415 tokens, recovering 63\% of the gap to untrimmed
prompts. Together they cut prefill 52\% relative to elision sent
directly, against 23\% for the scheduler and 7\% for the stabilizer
alone. ThunderAgent's pausing lowers median TTFT but raises p99 TTFT to
46--71\,s (this p99 includes paused time). It also lowers turns per
second by 21--30\% in this single-GPU closed loop; we did not tune it.

\begin{table}[t]
\centering\small
\caption{Residency and byte stability combined, on 96 real SWE-agent
sessions (1,729 turns, 32 concurrent, 2\,s mean tool time) on one H100
with an 8\,GiB KV cache; mean of 3 runs (s.d.\ $\le$4\% of the
mean for hit rate and prefill). Prefill in tokens per turn. Last rows:
stabilizer as an IPP plugin in a stock llm-d router (\cref{sec:llmd}).}\label{tab:residency}
\setlength{\tabcolsep}{2.4pt}\scriptsize
\begin{tabular}{llrrrrr}
\toprule
Scheduler & History & Hit & Prefill & p50 (ms) & p99 (s) & Turns/s \\
\midrule
direct & no trimming & 34\% & 4,272 & 922 & 2.6 & 4.76 \\
 & sliding elision & 43\% & 2,942 & 160 & 1.1 & 5.69 \\
 & + stabilizer & 48\% & 2,737 & 154 & 1.2 & 5.73 \\
\midrule
ThunderAgent & no trimming & 86\% & 904 & 73 & 70.8 & 3.74 \\
 & sliding elision & 56\% & 2,277 & 114 & 49.6 & 4.01 \\
 & + stabilizer & 73\% & 1,415 & 85 & 46.2 & 4.10 \\
\midrule
llm-d router & no trimming & 74\% & 1,719 & 80 & 120.7 & 3.44 \\
+ \texttt{thunder-} & sliding elision & 56\% & 2,265 & 102 & 124.6 & 3.26 \\
\texttt{agent} & + IPP stabilizer & 70\% & 1,580 & 81 & 123.2 & 3.35 \\
\bottomrule
\end{tabular}
\end{table}

\paragraph{Multiple replicas (S3).} By default, the stabilizer holds its
state in one gateway process. With several replicas, it stores the state
in Redis with an atomic compare-and-set (0.77\,ms per request vs.\
0.35\,ms locally). Across 2 replicas $\times$ 2 workers with random
routing, all 275 requests then forward what a single instance would,
190 of 275 without it. Every request always carries only content the agent sent.

\paragraph{Task success (S3).}\label{sec:success} Replays fix the agent's actions, so they cannot measure task success. We therefore ran SWE-agent v1.1.0 with Qwen3-30B-A3B on 100 SWE-bench Verified~\cite{swebenchverified} tasks, scored by SWE-bench's official test harness. Each run used an
engine with an empty cache and allows 75 model calls per task. We compare three configurations, sliding elision sent directly (4
runs), the same agent through the stabilizer (3 runs), and
\texttt{polling=5} (3 runs). Mean resolve rates are 15.5\%,
15.0\% and 17.3\%; identical baseline runs differ by up to 7 tasks. A paired bootstrap~\cite{efron} over tasks and runs gives stabilizer minus baseline $-0.5$ points [$-5.3$, $+4.3$] and \texttt{polling=5} minus baseline $+1.8$ [$-2.6$, $+6.6$]. Two one-sided tests (TOST)~\cite{tost} show the stabilizer equivalent to the baseline within $\pm$4.6 points. Compared to the baseline's 3,010 tokens, the stabilizer reduces computed prefill per call to 1,794 tokens and \texttt{polling} reduces it to 953. Total model time does not fall with the stabilizer (7,763 vs.\ 7,828\,s per run), because decoding dominates; \texttt{polling} cuts it 17\%. The stabilizer configuration reaches the agent's context limit more often, by 4.4 exits per run (CI [0.0, 9.2]). Deferred elisions keep old output for up to $k$ more
turns, so the growth bound should keep forwarded prompts below that
limit.

\takeaway{Batching placeholder replacements recovers 71--82\% of the
within-session loss in the agent, and 46\% in the serving path
(\cref{tab:where}), with no measurable change in task success
(\cref{sec:success}). The serving-path version costs a placeholder list
per agent version and a session header.}

\section{Canonicalizing Equivalent Context}\label{sec:canon}

Where context is re-spelled across requests, the gateway can rewrite it into one form, so that an unmodified exact-match cache serves all spellings.
We evaluate code and then tool schemas, covering validation, prefill
savings, and accuracy cost.

\subsection{Code}

Coding assistants put reference code in the prompt. This can be a
team's helper functions under each developer's own names, or the same
algorithm in another language. The code canonicalizer rewrites each
reference function, using tree-sitter for Python, JavaScript and Java,
to the highest level that is sound for it. L1 normalizes layout and
drops comments. L2 also renames every local name in order
of first use (\texttt{f0}, \texttt{v0}, \ldots), keeping library and
field names. L3 translates the function into a small language-neutral
notation, so equivalent Python, JavaScript and Java share text.

\begin{figure}[t]
\begin{lstlisting}
# developer A                # developer B
def bsearch(arr, target):    def find(nums, key):
    lo = 0                       left = 0
    hi = len(arr) - 1            right = len(nums) - 1
    ...                          ...

# both become, at level L2 (identical text):
def f0(v0, v1):
    v2 = 0
    v3 = len(v0) - 1
    ...
# BIND bsearch arr target lo hi     <- binding line
\end{lstlisting}
\caption{Equivalent code, different tokens. Both functions rewrite to one
canonical text, so the second request reuses the first one's KV cache.
The binding line maps canonical names back to the user's.}\label{fig:motiv}
\end{figure}

\Cref{fig:motiv} shows an example. When a level cannot handle a
construct, the function falls back to the next lower level. The
code the user asked to edit is never rewritten. Operations whose meaning differs across languages, such as Python's floored \texttt{\%} and JavaScript's truncated \texttt{\%}, map to distinct operations. A \emph{differential tester} runs the original and the rewritten version of every HumanEval-X function on the same inputs, and compares their outputs (\cref{tab:sound}). The inputs are the benchmark's own plus 40 randomly mutated inputs per task, run in each language's real runtime. The tester exposed five rewrite errors (e.g.\ Java compound assignment); after correction, 25.6k executions produce 0 mismatches.

\begin{table}[t]
\centering\small
\caption{Differential soundness of code rewriting on HumanEval-X~\cite{humanevalx} (164
tasks). Every rewritten function was run on the benchmark's inputs plus
40 mutated inputs per task, in the original runtime.}\label{tab:sound}
\begin{tabular}{llrrr}
\toprule
Language & Level & Functions & Executions & Mismatches \\
\midrule
Python & L3 & 85 & 3,078 & 0 \\
Python & L2 & 141 & 6,653 & 0 \\
JavaScript & L3 & 66 & 2,725 & 0 \\
JavaScript & L2 & 133 & 6,266 & 0 \\
Java & L3 & 35 & 1,570 & 0 \\
Java & L2 & 114 & 5,324 & 0 \\
\bottomrule
\end{tabular}
\end{table}

\begin{table}[t]
\centering\small
\caption{Where code savings come from (Qwen2.5-Coder-7B, 90 sequential
requests per cell): prefill reduction vs.\ baseline, on synthetic
workloads (renamed or rotated-language reference code, plus an
identical-text control). Sort is the stable order of retrieved
functions only.}\label{tab:ablation}
\setlength{\tabcolsep}{3pt}\footnotesize
\begin{tabular}{lrrrrr}
\toprule
Workload & Sort & L1 & L2 & L3 only & All \\
\midrule
JS rename (synthetic) & 1.00\x & 0.97\x & 3.90\x & 1.54\x & 4.07\x \\
Py rename (synthetic) & 1.01\x & 0.98\x & 5.02\x & 1.56\x & 4.94\x \\
Cross-language (synth.) & 1.04\x & 1.00\x & 2.50\x & 2.51\x & 2.51\x \\
Identical (control) & 1.02\x & 0.97\x & 0.97\x & 1.02\x & 1.00\x \\
\bottomrule
\end{tabular}
\end{table}

\paragraph{Savings (S5).} \Cref{tab:ablation} separates the mechanisms. On synthetic workloads where each developer renames a team's functions, L2 provides most of the saving, reducing prefill by 3.9--5.0\x{} at an 81--85\% hit rate. Cross-language traffic gains 2.5\x{} from L3. The savings are the same on six models, and under a 2\,GiB KV cache
throughput rises 2.6\x. Real traffic contains little re-spelled code, so
we do not expect such gains there. Behind the llm-d Router with 4 pods, renamed prompts share no prefix
for the EPP to route by (2\% hit rate). Canonicalization creates a
shared prefix, reducing pool-wide prefill 4.3\x.

 On real CodeSearchNet repository sessions it reduces prefill only
1.14--1.22\x, almost entirely from stable \emph{ordering} of retrieved
functions. Only 0.1--2.7\% of functions recur under other names.

\paragraph{Renamed code can hurt answers (S5).} When reference code is only background, as eight unrelated functions
in the prompt, canonicalization leaves the HumanEval~\cite{humaneval}
pass@1 unchanged on the Qwen2.5-Coder models ($p\ge0.37$). It lowers
the pass@1 by 7.7 points on Mistral ($p=0.017$). The harder
case is a task that must \emph{call} a helper defined only in the
context, found by its documentation (\cref{tab:usectx}). On 150 such tasks, full canonicalization costs four of six models 10--56 points, mostly where L3 drops the docstring the task points to. Limiting rewriting to L1, which keeps names, removes the loss for four models but costs Mistral 20 points and Qwen2.5-72B 9. No single level is safe for every model. The
gateway therefore exposes the level as a per-model cap and a per-request
header for shadow A/B tests. Two variants recover part of the loss, keeping documentation comments
in L3 or using content-derived canonical names translated back in the
answer. Granite's pass rate nearly doubles, from 24.7 to 48.0.

\begin{table}[t]
\centering\small
\caption{Tasks that must find and call a renamed helper defined in context
(150 per model). Pass rate (\%); $^*$ marks $p<0.05$ vs.\ baseline, paired sign
test. L3+doc keeps documentation. Addr. means content-addressed names
mapped back in the answer.}\label{tab:usectx}
\setlength{\tabcolsep}{2.2pt}\footnotesize
\begin{tabular}{lrrrrr}
\toprule
Model & Base & All levels & L3+doc & Addr. & L1 only \\
\midrule
Qwen2.5-Coder-7B & 91.3 & 76.0$^*$ & 84.7$^*$ & 76.7$^*$ & 89.3 \\
Qwen2.5-Coder-32B & 86.7 & 82.7 & 86.0 & 84.7 & 86.0 \\
Qwen2.5-72B & 84.7 & 82.0 & 83.3 & -- & 75.3$^*$ \\
gpt-oss-120b & 91.3 & 74.0$^*$ & 76.7$^*$ & -- & 90.7 \\
Mistral-Small-24B & 88.0 & 78.0$^*$ & 84.7 & 79.3$^*$ & 68.0$^*$ \\
Granite-8B-Code & 80.7 & 24.7$^*$ & 50.0$^*$ & 48.0$^*$ & 80.0 \\
\bottomrule
\end{tabular}
\end{table}

\subsection{Tool schemas}

Client libraries (SDKs) generate tool schemas from typed code, and
different SDKs spell the same tool differently. We serialized 300 tool
sets from the public Hermes function-calling dataset~\cite{hermesfc}
through six client stacks. No set is spelled the same by all six
(4.0 distinct texts per set on average). We define three levels that rewrite the
\texttt{tools} field before the chat template renders it. J1 sorts
object keys (JSON objects are unordered). J2 sorts tools by name (off by
default). J3 normalizes equivalent schema spellings. It drops
auto-generated titles, inlines shared \texttt{\$defs}, and removes
empty defaults such as \texttt{items:\{\}}. It also writes an optional
field as its plain type instead of a type-or-null union. It leaves any
schema using a keyword outside an allowlist (e.g.\
\texttt{allOf}, conditionals) unchanged.
We validate J3 by testing rather than proof. For 3.6k schemas, we generated 144k valid and deliberately invalid
argument objects. A JSON-Schema validator accepts exactly the same
objects under the original and the rewritten schema. One difference remains. J3 treats an explicit \texttt{null} for an
optional field as omitted.

\paragraph{Savings (S6).} On the 211 Hermes toolboxes with at least four tools, the six
spellings render to 3.00 distinct prompts per toolbox. J1 reduces this
to 2.41, and J1+J3 to 1.15. We also test 49-tool toolboxes (7--10k-token prompts) in a uniform
six-SDK mix, a worst case for the baseline. On Qwen3-30B-A3B,
Mistral-Small-24B and Granite-3.3-8B, capacity rises 1.5--2\x{} under a
p99 TTFT $\le$ 5\,s target. On SGLang~\cite{sglang}, a second
serving engine, prefill falls 1.8\x{} rather than 2.3\x. The effect
is not specific to vLLM. With a 96\,GiB CPU KV tier, however,
both arms hit 99.9\% and the capacity gain shrinks to 1.0--1.5\x. Offload
stores every variant that canonicalization would have merged.
Canonicalization without a CPU tier roughly matches the baseline with one; combining them gives no further gain.

\begin{table}[t]
\centering\small
\caption{Tool-call function-name accuracy (\%), 1,266 paired requests per
model (211 toolboxes $\times$ 6 SDKs), temperature 0. Change vs.\ Base in
points with a 95\% CI that resamples whole toolboxes; $^*$ marks a CI that excludes 0.
J1--J3 = J1+J2+J3, all levels.}\label{tab:tooldiag}
\setlength{\tabcolsep}{2.2pt}\footnotesize
\begin{tabular}{lrrrrr}
\toprule
Model & Base & J1 & J3 only & J1+J3 & J1--J3 \\
\midrule
Qwen3-30B-A3B & 96.9 & $-0.2$ & $+0.1$ & $-0.2$ & $-1.3$ \\
Mistral-Small-24B & 94.7 & $-1.5^*$ & $-0.6$ & $-1.9^*$ & $-0.9$ \\
Granite-3.3-8B & 96.9 & $-1.2$ & $-0.2$ & $-1.3$ & $-1.5$ \\
\midrule
Distinct prompts/box & 3.00 & 2.41 & 2.01 & 1.15 & 1.15 \\
\bottomrule
\end{tabular}
\end{table}

\paragraph{Per-call tool shortlisting.} The shortlisting harness of
\cref{tab:traces} re-selects its tools on every call. A
gateway can instead send, per stream, the union of all tools offered so
far, appending newly offered tools at the end. The tool list then only
grows. Replayed offline on its 15,033 calls, this raises reuse against
the previous call from 71.5\% to 91.9\%. It reduces computed prefill
3.1\x{}, at the cost of 14\% longer prompts. We measured the accuracy
cost on a live engine. We sent 1,063 sampled calls from the 300 sessions
twice at temperature 0 to Qwen3-30B-A3B, once with the recorded
shortlist and once with the pinned union. We scored both against the tool
call that the session's original model records (one of three frontier
models). Pinning costs 1.7 points of agreement (62.4\% vs.\ 64.1\%,
paired session-clustered CI $[-4.7, -0.6]$) at 40\% longer prompts on
this sample. The cost is uneven across ground-truth models, from a gain of 1.4
points against DeepSeek-V3.2's recorded calls to losses of 3.8 against
Kimi-K2.5's and 3.0 against Gemini 3 Pro's. On the 341
calls where the arms coincide, repeating the request changes the answer
6.5\% of the time. Engine nondeterminism at temperature 0 is thus of
the same order as the cost of pinning.

\paragraph{Key order matters to some models.} We measured tool-call
accuracy with each model's own vLLM tool parser on 1,266 paired requests per model (\cref{tab:tooldiag}). Key sorting alone (J1) costs Mistral 1.5 points (22 requests lost, 3 gained) and nothing on Qwen3. J3 alone, which keeps the client's key order, stays within $\pm$0.6
points on all three models. It merges less, leaving 2.0 distinct prompts
per toolbox instead of 1.15. Argument validity is unchanged everywhere; repeating identical requests changes 0--4 answers.

\subsection{When does rewriting reduce latency? (S7)}\label{sec:pays}
At light load TTFT grows almost linearly with computed prefill
($c_p = 20$--$24\,\mu$s per token on one H100 with Qwen2.5-Coder-7B). A rewrite therefore pays
off when it saves about 42--50 tokens per millisecond of rewrite cost.
Renamed and cross-language code saves 400--1,800 tokens and 6--31\,ms;
real repository sessions are near break-even. Because the saving depends
on the traffic, the gateway decides online per tenant or repository with
an $\epsilon$-greedy controller fed by \texttt{cached\_tokens}. On a mixed
population, it enabled rewriting only for the team with renamed shared
code (median TTFT 54 to 32\,ms). It captured 90\% of the always-on
saving.

\takeaway{Canonicalization preserves program semantics in our differential
tests (\cref{tab:sound}), adds little latency (\cref{sec:system}), and
reduces prefill where equivalent context is re-spelled
(\cref{tab:ablation}). In the agent traffic we study such context is rare
(\cref{sec:where}). A CPU KV tier recovers much of what canonicalization
would save for tool schemas. Its effect on answer accuracy depends on
the model (\cref{tab:usectx,tab:tooldiag}).}

\section{Fitting Into llm-d}\label{sec:llmd}

\begin{table*}[t]
\centering\small
\caption{llm-d agentic use cases, what breaks their prefix, and the fix.
All rows are built and measured here.}\label{tab:llmd}
\begin{tabular}{L{4.6cm}L{6.4cm}L{5.4cm}}
\toprule
Use case & What breaks the prefix & Fix (where) \\
\midrule
Coding agents with sliding elision & old tool output replaced by markers every turn & \texttt{history-stabilizer} plugin (IPP; \cref{sec:session}) \\
Responses API agents & compaction call, \texttt{tool\_search} loads, tool-call cap & Agentic API patches (below) \\
Toolboxes from several SDKs & re-spelled schemas; re-encoded bodies~\cite{router2590} & \texttt{canon-tools} plugin (IPP) \\
Multi-tenant pools & cross-tenant timing leaks~\cite{auditcache} & per-tenant cache salt \\
\bottomrule
\end{tabular}
\end{table*}

\Cref{tab:llmd} maps llm-d's agentic use cases to what breaks their prefix
and where a fix belongs. We built and measured three components, a
history-stabilization plugin, a tool-schema plugin for the IPP, and
patches to vLLM Agentic API.

\paragraph{History stabilization in the router.} The IPP runs before the EPP, so the EPP's scorers see the stabilized prompt. Our
\texttt{history-stabilizer} plugin~\cite{ipp} is a Go port of the gateway's
stabilizer. It reads the session id from the same headers as llm-d's
\texttt{agent-identity} plugin~\cite{agentidentity} (\texttt{x-session-id}, and the headers
Claude Code, OpenCode and Codex send). One header therefore drives both
stabilization and ThunderAgent admission~\cite{llmd2964}. Like \texttt{canon-tools}, it
splices only the \texttt{messages} bytes. On 18,155 turns of 730 sessions
(240 real trajectories), the Go and Python versions forward
byte-identical prompts. In a stock llm-d router with
\texttt{thunder-agent} in front of the engine of \cref{tab:residency},
per-request headers turned it on or off (last rows). With elision, it cuts prefill per turn
by 30\% (2,265 to 1,580 tokens) and median TTFT by 21\%. This is below
the 1,719 tokens of untrimmed prompts, which are longer. In every configuration llm-d's alpha admission gate held paused
sessions up to two minutes (p99, \cref{tab:residency}).

\paragraph{A tool-schema plugin for the Inference Payload Processor.}
The llm-d Inference Payload Processor (IPP)~\cite{ipp} is a pluggable
Envoy external-processing (ext-proc)~\cite{envoyextproc} service beside the router's proxy. It sees the full request body and may rewrite it. The IPP chooses which
pool serves a request, and the EPP chooses the pod. This makes the IPP
the natural place for J1--J3. Our Go plugin, \texttt{canon-tools}, replaces only the bytes of the
\texttt{tools} field and forwards the rest of the body verbatim. A 29-line IPP patch adds this raw forwarding, so unmodified fields are never decoded and re-encoded~\cite{router2590}. It offers J1+J3 and an order-preserving level.
Its output is byte-identical to our Python reference on 169,578
differential cases. These cover every Hermes tool set in six SDK
spellings, MCP tool sets, adversarial and 30k fuzzed schemas. On Qwen2.5-Coder-7B with a 600-request six-SDK mix of Hermes toolboxes,
it reduces computed prefill by 2.7\x{} (80.3k to 29.7k tokens). This
matches the Python gateway on the same engine. Sending \cref{tab:tooldiag}'s requests through the plugin to Mistral
matches. J1+J3 reaches 81\% hit at $-1.8$ points of accuracy. The
order-preserving level reaches 67\% at a non-significant $-0.6$.

\paragraph{Patches to vLLM Agentic API (S8).} llm-d's agentic guide~\cite{llmdagentic} deploys this server in front of the llm-d Router. It keeps Responses-API conversations in Postgres and rebuilds each turn's
prompt from storage. We patched five paths that rewrite the
prefix~\cite{agenticapi69} (1,401 Rust tests pass). The compaction call
dropped the tools, reasoning settings and \texttt{cache\_salt}.
\texttt{tool\_search} rewrote the catalog and reinserted loaded tools
mid-list. Compaction could fire mid tool loop. Built-in tools vanished
after the \texttt{max\_tool\_calls} cap. \texttt{cache\_salt} was not
carried across turns. A test client drives multi-turn conversations with
tools, \texttt{tool\_search}, compaction and a call cap (\cref{tab:aapi}). We tested on Qwen3-30B-A3B (24 conversations $\times$ 3 runs per version,
fresh engine each). The default patches raise the cached share of the
compaction summary call from 1.6\% to 92\%. The round after the tool-call cap rises from 11\% to 99\%. On the main workload, the default patches reduce prefill per completed conversation by 28\% against stock v0.9.0 (14,052 to 10,102 tokens). Two opt-ins, a frozen \texttt{tool\_search} tool list and turn-boundary-only compaction, reduce it by 61\% (to 5,490). Total prefill per run falls 38\% and 64\%.
Turn-boundary compaction also removes 35 failed requests caused by mid-loop compaction in the stock server. The \texttt{tool\_search} change has a cost. Calls to not-yet-loaded tools rise from 4.1\% to 10.2\% of responses (7.8\% with opt-ins), and failed responses rise from 12 to 27. The catalog therefore needs a loaded/unloaded marker before upstreaming.

\begin{table}[htbp]
\centering\small
\caption{vLLM Agentic API on Qwen3-30B-A3B. The share of each
upstream call's prompt
served from cache, by call position. Stock
v0.9.0 / patched (defaults) / patched with opt-ins; the last row is on
\texttt{main}, where the tool-call cap is enforced.}\label{tab:aapi}
\setlength{\tabcolsep}{3pt}\footnotesize
\begin{tabular}{lrrr}
\toprule
Call & Stock & Patched & + opt-ins \\
\midrule
Within a tool loop & 88.9 & 89.1 & 87.8 \\
Turn boundary & 98.5 & 98.6 & 98.4 \\
After a \texttt{tool\_search} load & 43.8 & 47.9 & 93.7 \\
Compaction summary call & 1.6 & 92.4 & 98.3 \\
First call after compaction & 79.9 & 82.4 & 72.0 \\
After the tool-call cap (\texttt{main}) & 10.9 & 98.6 & -- \\
\midrule
Total prefill per run (k tokens) & 285 & 178 & 102 \\
\bottomrule
\end{tabular}
\end{table}

\paragraph{Two rules for every stage.} Never re-serialize a field a
stage does not change. Treat key order in tool schemas as
meaningful~\cite{bifrost}: it reaches the prompt and can change answers
(\cref{tab:tooldiag}).

\section{Testbed Operating Experience}\label{sec:ops}

Running our components against real engines and agents (\cref{tab:status})
surfaced failures that offline replays missed.

\begin{table}[htbp]
\centering\footnotesize
\caption{Where each component ran, and how it was exercised.}\label{tab:status}
\setlength{\tabcolsep}{2.5pt}
\begin{tabular}{L{2.0cm}L{3.5cm}L{2.35cm}}
\toprule
Component & Exercised by & Status \\
\midrule
Gateway + stabilizer & 3 live SWE-bench runs (16.6k calls; in one, 2,878 deferrals, 64 resets, 0 fail-opens) & Kubernetes Deployment, 2 replicas \\
\addlinespace
Schema and code canonicalizers & 9 GPU workloads, 6 models, 1--4 engines & same gateway \\
\addlinespace
IPP plugins & 170k schema differential cases, 18k stabilizer golden
turns, 9 llm-d runs & need a 29-line IPP patch \\
\addlinespace
Agentic API patches & 1,401 Rust tests; 72 conversations per version & not yet upstreamed \\
\bottomrule
\end{tabular}
\end{table}

\paragraph{Version drift in agent output.} \emph{Symptom.} The stabilizer deferred nothing on SWE-agent 1.x.
\emph{Cause.} SWE-agent 1.x changed its placeholder text, so every
elision looked like an edit and reset the session. \emph{Signal.} A
deferral rate near zero with many resets means the placeholder list is
stale.

\paragraph{Re-encoding changes prompts.} \emph{Symptom.} Hit rates drop with no client change. \emph{Cause.} A
stage decodes the body into a map and encodes it again, reordering
keys; two llm-d Router components did (issues \#2590,
\#2621~\cite{router2590}). \emph{Signal.} Hash the rendered prompt
before and after each stage.

\paragraph{Engine behavior that templates hide.} \emph{Symptom.} A patch that looks correct still misses the cache.
\emph{Cause.} vLLM v0.23 drops every tool from the rendered prompt
when \texttt{tool\_choice} is \texttt{none}. Our compaction patch therefore keeps \texttt{tool\_choice} at
\texttt{auto} and retries without tools if the model calls one. The Qwen3 chat template and gpt-oss's Harmony format also drop earlier
turns' reasoning, breaking the prefix at every new user turn. \emph{Signal.} Read the per-request cached tokens by position
(\cref{tab:aapi}).

\paragraph{Added latency in the hop (S8).} \emph{Symptom.} 42\,ms is added to every request on a reused
connection. \emph{Cause.} With several workers, the inherited listening
socket hides
its protocol, so Nagle's algorithm is never
disabled~\cite{rfc896} (\texttt{TCP\_NODELAY}). A three-line patch
reduces it to 0.34\,ms.

\section{Related Work}\label{sec:related}

\paragraph{Keeping cached prefixes alive.} Our work builds on exact prefix sharing \cite{vllm,sglang,chunkattention,hydragen}. Agent-aware
engines keep an agent's KV cache resident across tool calls
(InferCept~\cite{infercept}, Continuum~\cite{continuum},
KVFlow~\cite{kvflow}, Pythia~\cite{pythia}); Agentix schedules agent
programs~\cite{autellix}.
Pensieve~\cite{pensieve} and CachedAttention~\cite{cachedattention} tier
multi-turn state. Routers send requests to the replica holding their
prefix~\cite{preble,dualmap,llmdkv}, with llm-d adding session
affinity~\cite{router1979}. Mooncake~\cite{mooncake} and
CacheGen~\cite{cachegen} add storage tiers. These systems assume the
next prompt starts with the previous one's bytes; our work makes this
hold more often, and composes with them.

\paragraph{Residency versus byte stability.} ThunderAgent
\cite{thunderagentpaper} pauses and restores agent programs to avoid KV
thrashing. Its cost model assumes recompute arises only from
eviction. We study the
complementary source, prompt rewrites, which no residency policy avoids
(\cref{tab:residency}).

\paragraph{Keeping prompts byte-stable.} Harnesses keep prompts stable by
convention~\cite{codexcli,goose,pydanticai,aider,openhandscond,sweagentpolling},
following vendor guidance~\cite{openaicache,anthropiccache,manus}. The
cache boundary's position affects cost and latency~\cite{dontbreakcache}.
TokenPilot~\cite{tokenpilot} and ReFold~\cite{refold} batch their
rewrites inside the agent. LiteLLM hashes a sorted-key prefix to route~\cite{litellmcache}. Copilot
traces show 90\% KV hits within a turn but 55\% across
turns~\cite{copilottraces}; TraceLab~\cite{tracelab} and cloud
traces~\cite{kvwild} characterize reuse. We work in the serving path and validate every rewrite.

\paragraph{Approximate and semantic reuse.} Position-independent reuse
\cite{cacheblend,epic,kvlink,blockattn,turborag,ape,kvcomm,kvrepurpose,lmcache2306},
semantic reuse~\cite{semsharekv,kvshare,gptcache,gencache} and new
application APIs~\cite{promptcache,parrot} trade exactness or
compatibility. We reuse KV only for identical text.

\paragraph{Context management and code.} Observation masking,
summarization~\cite{complexitytrap,acon} and prompt
compression~\cite{llmlingua,longcodezip,minify} reduce token counts and
lose prefix reuse (\cref{sec:where}). Clone
detectors normalize identifiers as L2 does~\cite{ccfinder,nicad,deckard}.
Renaming hurts code models~\cite{recode,natgen}. Reordering LLM queries
raises reuse in relational analytics~\cite{liu2025relational}.

\section{Lessons and Limitations}\label{sec:lessons}

\paragraph{Lessons.}
\begin{enumerate}
\item \emph{Measure redundancy before canonicalizing.} Re-spelled
context was rare in every trace (\cref{sec:where}).
\item \emph{Examine reuse within sessions.} Loss concentrated in tool
shortlisting (27.4\%, \cref{tab:traces}) and elision (95\% to 70\%,
\cref{tab:where}).
\item \emph{Residency and stable bytes need each other.} ThunderAgent
recovered eviction losses (34\% to 86\%) but not rewrite losses (56\%).
Together they cut prefill 52\%, against 23\% from the scheduler and 7\%
from the stabilizer (\cref{tab:residency}). Once a pool saturates, the
stabilizer saves little (\cref{tab:capacity}).
\end{enumerate}

\paragraph{Guidance for operators.} Prefer an agent's own batching option; otherwise enable the stabilizer
with a growth bound below the agent's context limit (\cref{sec:success}). Pin growing tool lists for
shortlisting harnesses (1.7-point cost). Prefer a CPU KV tier to
canonicalization, and canonicalize only where telemetry shows re-spelled
context (\cref{sec:canon}).

\paragraph{Threats to validity.} \emph{Prevalence.} Sliding elision is opt-in in current releases
(\cref{tab:survey}); threshold rewrites are the default.
\emph{Granularity.} Trace blocks are 64 tokens or characters (vLLM
uses 16), so partial-block reuse is not counted. \emph{Replay
fidelity.} Replays fix the agent's actions and, except in
\cref{tab:residency,tab:capacity}, use unbounded caches.
\Cref{fig:agentxcache} is a simulation (approximate LRU, one best-case
shared cache, all sessions concurrent). Its ideal row reproduces the
trace's unbounded measurement, but its eviction dynamics were not
engine-validated. \emph{Scale.} One model per live run; task success rules out only
effects above about 5 points. \emph{Mechanism.} The stabilizer
re-sends content the agent dropped, so privacy-eliding sessions should
not use one. \emph{Deployment.} No component has served
production traffic.

\section{Conclusion}\label{sec:conclusion}

Batched history rewrites and node-scale eviction still lose prefill.
ThunderAgent, a residency scheduler, keeps an agent's KV cache in
memory between tool calls. Our history stabilizer batches an agent's
history rewrites in the serving path. Together they remove 38\% of the
prefill ThunderAgent leaves. Alone, with sessions evicting each other's
cache, the stabilizer saves only 7\%.
We will release all code and results.

{\footnotesize\raggedright
\bibliographystyle{plain}
\bibliography{refs}}

\end{document}